\documentclass[reprint,aps,prb,floatfix,superscriptaddress,nobibnotes,longbibliography]{revtex4-2}
\usepackage{graphicx}
\usepackage{tikz}
\usepackage{amsmath,amssymb}
\usepackage{xcolor}

\graphicspath{{figs/}}

\begin{document}
\title{Beyond ideal proximity in hybrid nanostructures: a unified ballistic-diffusive description}
\author{C. Palacios-Marengo}
\affiliation{Departamento de F\'{\i}sica Te\'orica de la Materia Condensada,  Universidad Aut\'onoma de Madrid, 28049 Madrid, Spain}
\affiliation{Condensed Matter Physics Center (IFIMAC) and Instituto Nicol\'as Cabrera, Universidad Aut\'onoma de Madrid, 28049 Madrid, Spain}
\author{C. A. Balseiro}
\affiliation{Centro Atómico Bariloche and Instituto Balseiro, 8400 Bariloche, Argentina}
\author{E. J. H. Lee}
\affiliation{Departamento de F\'{\i}sica de la Materia Condensada, Universidad Aut\'onoma de Madrid, 28049 Madrid, Spain}
\affiliation{Condensed Matter Physics Center (IFIMAC) and Instituto Nicol\'as Cabrera, Universidad Aut\'onoma de Madrid, 28049 Madrid, Spain}
\author{A. Levy Yeyati}
\email{a.l.yeyati@uam.es}
\affiliation{Departamento de F\'{\i}sica Te\'orica de la Materia Condensada,  Universidad Aut\'onoma de Madrid, 28049 Madrid, Spain}
\affiliation{Condensed Matter Physics Center (IFIMAC) and Instituto Nicol\'as Cabrera, Universidad Aut\'onoma de Madrid, 28049 Madrid, Spain}
\date{\today}

\begin{abstract}
We present a Green-function approach that describes superconductor--semiconductor hybrid devices with the ballistic semiconducting channel and the diffusive superconducting shell treated on equal footing. The shell is represented by a lattice of superconducting nodes connected among themselves and to the channel by random hopping elements. Averaging over disorder within the self-consistent Born approximation reduces the shell to the Usadel equations, while the channel keeps its full microscopic Hamiltonian, including spin-orbit coupling and orbital effects. The method can be extended to non-equilibrium conditions within the Keldysh formalism and, with a self-consistent order parameter, conserves current exactly. As an illustration, we apply the method to represent 1D proximitized nanowires. In a field parallel to the wire, inverse proximity broadens the topological transition, with a width set by the quasiparticle damping induced by the shell. In a perpendicular field, supercurrent loops form between wire and shell and the phase drop in the film partially screens the Peierls phase in the wire depending on its stiffness. The resulting tilt of the quasiparticle spectrum produces a strongly non-reciprocal nonlocal conductance in both the trivial and the topological regimes, and renders the effective zero-energy Hamiltonian genuinely non-Hermitian: the topological transition splits into a pair of exceptional points and a weak skin effect appears. Finally, we show how the current injected from a biased lead redistributes between wire and shell, while the nonlocal signals, set at the ends of the device, remain essentially unaffected.
\end{abstract}

\maketitle

\begin{figure*}[tp]
\includegraphics[width=0.8\textwidth]{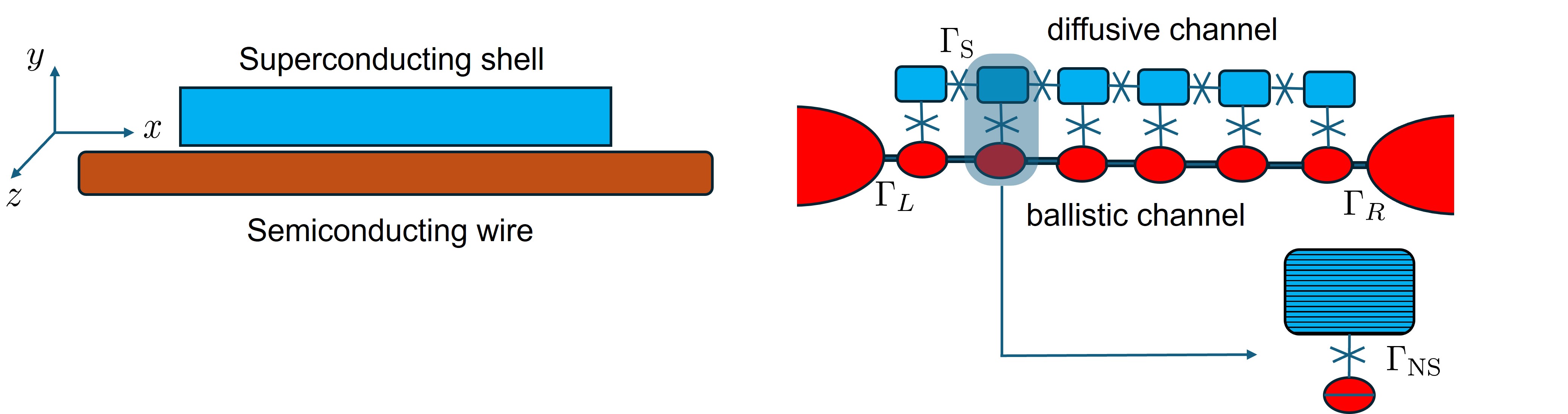}
\caption{Left: scheme of the device, a semiconducting nanowire proximitized by a thin superconducting shell. Right: lattice model, where the red and grey dots represent the sites of the semiconducting channel and the superconducting nodes of the shell, respectively. Full lines connecting dots represent well defined hopping elements, while those with a cross indicate random ones. To explore the transport properties we add normal leads at both ends of the wire and assume that the superconductor is grounded.}
\label{scheme}
\end{figure*}

\section{Introduction}
Hybrid nanostructures combining semiconductors and superconductors have been a leading platform in the search for engineered phases of matter, such as topological superconductivity \cite{Lutchyn2018,Prada2020}, and for the study of basic phenomena, such as the Josephson effect, under novel conditions \cite{Doh2005,vanWoerkom2017,Tosi2019,FJ2022,Haxell2023}. Hybrid junctions have, in turn, been explored as tunable circuit elements for designing new types of qubits, like the so-called gatemons \cite{Larsen2015, deLange2015, Casparis2016, Luthi2018, Larsen2020, CasalIglesias2026, Pitavidal2027}. 

The proximity effect in these systems has been described using different levels of approximation. The most common describes it as a constant local pairing term acting on the conduction or valence bands of the semiconductor \cite{Lutchyn2010,Oreg2010,Arrachea2024,Baba2026}. A more refined approach uses Green-function techniques in which the degrees of freedom of the superconductor are integrated out and included as an energy-dependent self-energy \cite{Sau2010,Stanescu2011,Stanescu2013_prox,Cole2015,Reeg2017}. Much more computationally demanding approaches describe the semiconductor and the superconductor on the same footing by means of discretized $k\cdot p$ or free-electron-like models \cite{Winkler2019}. An important ingredient that is typically missing (or difficult to include) in these models is the diffusive character of transport in the superconductor \cite{Kiendl2019}. Moreover, to our knowledge, none of the existing approaches gives access to how currents are spatially distributed within the device under applied fields or voltages; induced currents have only been addressed in equilibrium \cite{Wojcik2018,Winkler2019}.

In purely metallic devices the diffusive character is adequately taken into account by quasiclassical Green functions, more concretely by the Usadel equations \cite{Usadel1970,Belzig1999}. As shown, for instance, in~\cite{LeSueur2008}, Usadel equations provide an accurate semi-analytical description of proximity effects in metallic devices. However, these techniques are not adequate for the nearly ballistic regime characteristic of high-mobility 2DEGs or one-dimensional channels in semiconducting heterostructures. A technique that describes both regimes in a unified manner is therefore highly desirable.

A first step in this direction was taken in Ref. \cite{Bergeret2005}, where some of us considered ferromagnet--superconductor multilayers in which the coupling between layers could be ballistic, diffusive, or any combination of both. The approach combines a lattice Hamiltonian with elements of quasiclassical theory: Hopping elements are either well defined (ballistic) or fluctuating (diffusive). The disorder average is performed keeping only local correlations within the self-consistent Born approximation (SCBA), which was shown to lead to the Usadel equations in the absence of non-fluctuating hoppings. In this way, the method provides a semi-analytical way to account for disorder. 

In this work we extend the method to proximitized semiconductor nanowires, of the type used in the search for Majorana bound states and in many other transport studies \cite{Mourik2012,Deng2016}. The question that typically remains obscure is whether conduction in these types of devices occurs through the semiconductor or through the shell \cite{Ibabe2023}. A related question concerns the proximity effect in the presence of magnetic fields, which could be relevant to the diode effect in Josephson junctions on these platforms \cite{Baumgartner2022, Legg2022, Souto2022, Ciaccia2023, Lotfizadeh2024, Santra2026}. In particular, a field perpendicular to the wire threads flux between wire and shell and drives circulating currents, whose consequences for the spectrum and for transport have received little attention. Moreover, we extend the method to non-equilibrium situations which requires full use of the Keldysh formalism \cite{Keldysh1964,Merino2024}.

The paper is organized as follows. In Sec.~\ref{sec:model} we introduce the model and the self-consistent equations, and show how the momentum integrations can be carried out analytically. Section~\ref{sec:currents} gives the expressions for the currents and the gap equation, and discusses current conservation. In Sec.~\ref{sec:parallel} we analyze the equilibrium properties of a wire in a parallel field, with emphasis on the broadening of the topological transition by inverse proximity. Section~\ref{sec:perp} is devoted to a perpendicular field: the appearance of loop currents and their dependence on the film stiffness; the Doppler shift of the spectrum; non-reciprocal transport and current distributions out of equilibrium. In Sec.~\ref{sec: non-hermitian} we discuss how features that can be associated with non-hermitian topology emerge within this formalism when a perpendicular field is applied, and Sec.~\ref{sec:conclusions} contains our conclusions.

\section{Model for a proximitized nanowire}
\label{sec:model}

For the sake of concreteness, in this work we consider a simple 1D geometry, like the one depicted on the left of Fig.~\ref{scheme}. As shown on the right of this figure, we represent the hybrid device using a lattice model hosting two channels: a ballistic one corresponding to the semiconductor wire (hereafter indicated by N) and a diffusive one corresponding to the superconductor shell (S). While in the N channel we consider a single spin-degenerate level per site, with the associated fermionic creation operator $c^{\dagger}_{i\sigma}$; each of the nodes in the S channel hosts many quantum levels, with associated operators $\psi^{\dagger}_{i,k,\sigma}$. Eventually, we will take the continuous limit assuming a constant density of states per spin $\nu$ on the nodes in the S channel. This system is described by a total Hamiltonian $H = H_{\rm N} + H_{\rm S} + H_{\rm T}$, where
\begin{eqnarray}
H_{\rm S} &=& \sum_{i,k,\sigma} \left(\epsilon_{i,k}-\mu_i\right) \psi^{\dagger}_{i,k,\sigma} \psi_{i,k,\sigma} \nonumber\\
&& + \sum_{i,k} \Delta_i \psi^{\dagger}_{i,k,\uparrow} \psi^{\dagger}_{i,-k,\downarrow} + {\rm h.c.} \nonumber\\
H_{\rm N} &=& \sum_{i,j} C^{\dagger}_{i}\, {\cal H}_{ij}\, C_{j} \nonumber\\
H_{\rm T} &=& \sum_{i,k,\sigma} \delta t^{\rm NS}_{i,k} \psi^{\dagger}_{i,k,\sigma} c_{i,\sigma} \nonumber\\
&& + \sum_{i,k,k',\sigma} \delta t^{\rm S}_{i,k,k'} \psi^{\dagger}_{i,k,\sigma} \psi_{i+1,k',\sigma} + {\rm h.c.} \;.
\end{eqnarray}
In this model the Hamiltonian for the N channel is written in the spin-Nambu basis $C_i = (c_{i\uparrow}, c^{\dagger}_{i\downarrow}, c_{i\downarrow}, - c^{\dagger}_{i\uparrow})^T$ and contains the orbital and spin effects as specified below. On the other hand, the states on each of the S nodes are coupled by local pairing amplitude $\Delta_i$ in the usual BCS form. 
While within the ballistic channel the hopping elements are well defined, the couplings to the superconductor, $\delta t^{\rm NS}_{i,k}$, and between superconducting nodes, $\delta t^{\rm S}_{i,k,k'}$, are Gaussian random variables with local correlations,
\begin{eqnarray}
    \langle \delta t^{\rm NS}_{i,k} \delta t^{\rm NS}_{j,k'}\rangle &=& \delta t_{\rm NS}^2\, \delta_{ij} \delta_{k,k'} \nonumber\\
    \langle \delta t^{\rm S}_{i,k,k'} \delta t^{\rm S}_{j,k'',k'''}\rangle &=& \delta t_{\rm S}^2\, \delta_{ij} \delta_{k,k'''} \delta_{k',k''} \;.
\end{eqnarray}
As shown in Ref.~\cite{Bergeret2005}, in the absence of the wire the shell nodes reduce to a discretized Usadel equation, with a diffusion coefficient $\hbar D \sim \nu\,\delta t_S^2\, a^2$, where $a$ is the size of a node along the
wire. We further define the couplings $\Gamma_S \equiv \pi\nu\,\delta t_S^2$ and
$\Gamma_{NS} \equiv \pi\nu\,\delta t_{NS}^2$, so that $\Gamma_S \sim \hbar D/a^2$ while 
$\Gamma_{NS}$ sets the strength of the wire--shell
coupling and hence the induced gap. Notice that a realistic estimate would yield $\nu\sim 100 {\rm meV}^{-1}$ for Al nodes of $10\times100\times5\,{\rm nm}^3$ and $\Gamma_S\sim 10\,$meV for clean Al films with $D\sim 25-30\,{\rm cm^2/s}$ (see Appendix \ref{appendix:parameters}). However, we could also consider the case of softer superconducting films, which could be provided, e.g., by granular Al \cite{Rieger2023}, with a diffusion constant of three orders of magnitude smaller, where $\nu \Gamma_S \sim 1$.   

\subsection{Ballistic channel}
The N channel Hamiltonian can be expressed in terms of Pauli matrices $\tau_{\alpha}$ in particle-hole space and $\sigma_{\alpha}$ in spin space. The wire runs along $x$; the spin quantization axis $\sigma_z$ is chosen along the spin--orbit field, which for an interface electric field perpendicular to the shell lies in the plane of the shell, perpendicular to the wire. The on-site and hopping blocks are
\begin{eqnarray}
{\cal H}_{jj} &=& \epsilon_0\,\tau_z + V^{\parallel}_Z\,\sigma_x + V^{\perp}_Z\,\sigma_z \;, \nonumber\\
{\cal H}_{j,j+1} &=& e^{i q_n \tau_z}\left(-t_N\,\tau_z - i\alpha\,\sigma_z\tau_z\right)={\cal H}_{j+1,j}^\dagger \;,
\label{hops}
\end{eqnarray}
so that for a translationally invariant wire
\begin{equation}
\begin{split}{\cal H}(k) =&\; \big[\epsilon_0-2t_N\cos(ka+q_n\tau_z)\big]\tau_z \\ &+ 2\alpha\sin(ka+q_n\tau_z)\,\sigma_z\tau_z + V^{\parallel}_Z\,\sigma_x + V^{\perp}_Z\,\sigma_z \;.\end{split}
\label{Hk}
\end{equation}
Here $t_N$ is the nearest-neighbour hopping, $\epsilon_0=2t_N-\mu$ the on-site energy, with $\mu$ the chemical potential measured from the band bottom, $\alpha$ the Rashba spin--orbit coupling ($\alpha_R=2\alpha a$). A field $B_\parallel$ along the wire enters through the Zeeman term $V^{\parallel}_Z=\tfrac12 g\mu_B B_\parallel$. A field $B_\perp$ in the plane of the shell, perpendicular to the wire (i.e.\ along the spin--orbit axis), enters twice: through the Zeeman term $V^{\perp}_Z=\tfrac12 g\mu_B B_\perp$ and through the Peierls phase $q_n = e B_\perp y_{\rm eff} a/\hbar$ per bond, where $y_{\rm eff}$ is the effective separation between wire and shell. The factor $e^{iq_n\tau_z}$ gives electrons and holes opposite phases. Typical values of the parameters in this model for a system like InAs are provided in Appendix~\ref{appendix:parameters}.

\subsection{Self-consistent Born approximation}
The disorder-averaged advanced Green functions of the shell nodes, $G^a_i$, and of the wire, ${\cal G}^a$, satisfy
\begin{widetext}
\begin{eqnarray}
    G^a_i &=& \sum_k \left[ (\omega-i\eta)-(\epsilon_{i,k}-\mu_i)\tau_z - H_i - \Sigma^{{\rm diff, S},a}_i \right]^{-1}, \nonumber\\
    {\cal G}^a &=& \left[\omega - {\cal H} - \Sigma_{\rm leads} - \Sigma^{{\rm diff,N},a} \right]^{-1},
    \label{advanced-coupled}
\end{eqnarray}
where $\eta$ is a Dynes parameter accounting for inelastic relaxation in the shell, $H_i = \sigma_0\otimes({\rm Re}\,\Delta_i\,\tau_x - {\rm Im}\,\Delta_i\,\tau_y)$, ${\Sigma_{{\rm leads},ij}} = i\delta_{ij}(\Gamma_L\delta_{i1}+\Gamma_R\delta_{iN})\sigma_0\otimes\tau_0$ is the self-energy describing the coupling to the $L,R$ normal leads and
\begin{eqnarray}
    \Sigma^{{\rm diff,S},a}_i &=& \delta t^2_{\rm NS}\, \tau_z {\cal G}^a_{ii} \tau_z + \delta t_{\rm S}^2\, \tau_z\left(G^a_{i+1} + G^a_{i-1}\right) \tau_z \;, \nonumber \\
    \Sigma^{{\rm diff,N},a}_{i,j} &=& \delta_{ij}\, \delta t_{\rm NS}^2\, \tau_z G^a_i \tau_z \;.
    \label{selfenergies}
\end{eqnarray}
\end{widetext}
These equations correspond to the SCBA: the $\Sigma^{{\rm diff,N},S}$ self-energies correspond to non-crossing (rainbow) diagrams, with dressed internal lines. As shown in Ref.~\cite{Bergeret2005}, for an uncoupled S channel the $G^a_i$ are equivalent to a discretized solution of the Usadel equations. Thus the model interpolates between a fully ballistic channel and a diffusive superconductor described by quasiclassics. Furthermore, as described in Appendix~\ref{appendix:analytical}, analytical integrations over the $k$ index on the S nodes assuming a linear dispersion and for the N channel in a translational invariance case are possible.   

Notice that we consider two situations. In the \emph{bulk} case the wire and the shell are
translationally invariant along $x$; then $\Sigma_{\rm leads}=0$ and the wire
Green function is obtained by integrating over $k$ analytically
(Appendix~\ref{appendix:analytical}). In the \emph{finite} case, a wire of $N$ sites
(length $L=Na$) is covered by the shell along its whole length and contacted
at its ends, sites $1$ and $N$, by normal leads. We describe the leads in the
wide-band limit through $\Sigma_{\rm leads}$ in Eq.~(\ref{advanced-coupled}), with
couplings $\Gamma_{L,R}$; unless stated otherwise $\Gamma_L=\Gamma_R=0.125\,t_N$,
which corresponds to fairly transparent contacts.

\section{Non-equilibrium, bond currents and current conservation}
\label{sec:currents}
\begin{figure*}[tp]
\includegraphics[width=0.75\textwidth]{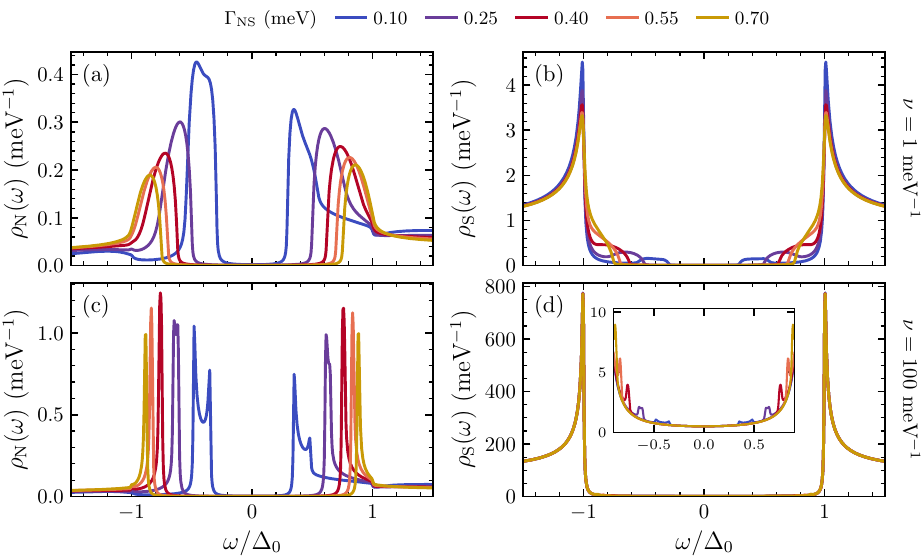}
\caption{LDOS at the wire (left) and the film (right) for the bulk case in the absence of a magnetic field and for increasing values of the coupling between channels $\Gamma_{\rm NS}$ for two values of the film normal DOS, $\nu$. The inset in (d) shows the subgap region in an enlarged scale. Parameters in Appendix \ref{appendix:parameters}.}
\label{fig:zerofield}
\end{figure*}
To describe non-equilibrium situations, like when a voltage, $V_{\alpha}$, is applied to the leads, we use Keldysh techniques \cite{Keldysh1964,Merino2024}. The $+-$ components are
\begin{widetext}
\begin{eqnarray}
   {\cal G}^{+-} &=& \left( {\cal I} + {\cal G}^r {\Sigma}^{{\rm diff,N},r} \right) {\cal G}^{(0),+-} \left({\cal I} + {\Sigma}^{{\rm diff,N},a} {\cal G}^a\right) + {\cal G}^r {\Sigma}^{{\rm diff,N},+-} {\cal G}^a \;, \nonumber\\
   G^{+-}_i &=& \sum_k \left[ (\omega+i\eta)-(\epsilon_{i,k}-\mu_i)\tau_z - H_i - \Sigma^{{\rm diff,S},r}_i \right]^{-1} \left(\Sigma^{{\rm diff,S},+-}_i + 2i\eta n_F(\omega)\right)\nonumber\\
   && \times\left[ (\omega-i\eta)-(\epsilon_{i,k}-\mu_i)\tau_z - H_i - \Sigma^{{\rm diff,S},a}_i \right]^{-1},
   \label{gpm-coupled}
\end{eqnarray}
\end{widetext}
where ${\cal G}^{(0),+-}={\cal G}^{(0),r} \Sigma^{+-}_{\rm leads}{\cal G}^{(0),a}$, with
$\Sigma^{+-}_{\rm leads}=\mathcal{N}\,(\Sigma^{a}_{\rm leads}-\Sigma^{r}_{\rm leads})$ and
$\mathcal{N}_{ij}=\delta_{ij}\big[P_e\,n_F(\omega-eV_\alpha)+P_h\,n_F(\omega+eV_\alpha)\big]$
for $i=1$ ($\alpha=L$) and $i=N$ ($\alpha=R$), and zero otherwise. Here $P_{e,h}=\tfrac12(\tau_0\pm\tau_z)$ project into the $e,h$ subspaces and $n_F(\omega)$ is the Fermi distribution. The other $+-$ self-energies have the same structure as Eq.~(\ref{selfenergies}). 
In the non-equilibrium calculations of Sec.~\ref{sec:noneq}, the shell is
grounded at its central node, $c_g$, through a superconducting reservoir at zero
voltage, with phase zero and gap $|\Delta_{c_g}|$. This adds to
$\Sigma^{\mathrm{diff},S}_{c_g}$ the terms
\begin{align}
\Sigma^{a}_{g} &= \Gamma_g\, \tau_z\, g^{a}_{\mathrm{BCS}}\, \tau_z , \label{eq:ground_a}\\
\Sigma^{+-}_{g} &= \Gamma_g\, n_F(\omega)\, \tau_z \big( g^{a}_{\mathrm{BCS}} - g^{r}_{\mathrm{BCS}} \big)\, \tau_z , \label{eq:ground_k}
\end{align}
where $g^{a}_{\mathrm{BCS}}$ is the normalized Green function of a bulk BCS
superconductor, given by Eq.~\ref{node} with $\Sigma^{\mathrm{diff},S}=0$, and
$\Gamma_g = 0.05$~meV. The grounding drains the current injected from the leads.

Once the Green functions are known, the current on each bond follows
from
\begin{eqnarray}
I^{N}_{j\to j+1} &=& \frac{e}{h}\!\int\! d\omega\,{\rm Re\,Tr}\big[\tau_z{\cal H}_{j,j+1}{\cal G}^{+-}_{j+1,j}(\omega)\big], \nonumber\\
I^{S}_{c\to c+1} &=& \frac{e}{h}\,\delta t_{\rm S}^2\!\int\! d\omega\,{\rm Re\,Tr}\big[G^{r}_{c+1}\tau_z G^{+-}_{c} \nonumber\\ && \qquad\qquad + G^{+-}_{c+1}\tau_z G^{a}_{c}\big],
\label{currents}
\end{eqnarray}
for the wire and the shell, respectively, together with the analogous expression for the current exchanged between a wire site and its node. In equilibrium, $G^{+-}=n_F(\omega)(G^a-G^r)$ and the currents reduce to integrals of advanced functions over occupied states, which we evaluate on the imaginary axis.

Current conservation at every node requires the order parameter to be determined self-consistently \cite{aly},
\begin{equation}
\Delta_c = \frac{\lambda}{2i}\int d\omega\;\frac12\left(\left[G^{+-}_c\right]_{12}+\left[G^{+-}_c\right]_{34}\right),
\label{gap}
\end{equation}
where $\lambda$ is the coupling constant corresponding to a $\Delta_0$ gap parameter in the bulk superconductor and the singlet average over the two spin blocks is needed for exact conservation. There are thus two self-consistency loops: the disorder average, Eqs.~(\ref{advanced-coupled})--(\ref{selfenergies}), and the local pairing, Eq.~(\ref{gap}). With both converged, node-by-node current conservation is satisfied to the accuracy of the outer loop; conversely, a frozen order parameter violates conservation by an amount of the order of the injected current. We solve the outer loop with Anderson mixing \cite{Walker2011}.

\section{Parallel field: inverse proximity and the topological transition}
\label{sec:parallel}

To illustrate the effect of the coupling between the ballistic and diffusive channels, we show in Fig.~\ref{fig:zerofield} the local density of states (LDOS) on both channels for a bulk system at zero external field for increasing values of $\Gamma_{\rm NS}$, with the wire parameters indicated in the Appendix~\ref{appendix:parameters}. For the film we assume a bulk gap $\Delta_0 \sim 0.2 \, {\rm meV}$ appropriate for Al, $\Gamma_S \sim 10 {\rm meV}$, while for $\nu$ we consider two values: in the upper panels of Fig.~\ref{fig:zerofield} we use an artificially small value $\nu = 1/{\rm meV}$ and $\nu = 100/{\rm meV}$ in the lower panels. As can be observed, for the small $\nu$ value, there is a strong inverse proximity effect, with states filling the S gap with increasing $\Gamma_{\rm NS}$. For the more realistic $\nu$ value the inverse proximity effect is highly reduced, although the induced gap into the N channel is not significantly affected.

\begin{figure}[tbp]
\includegraphics[width=\columnwidth]{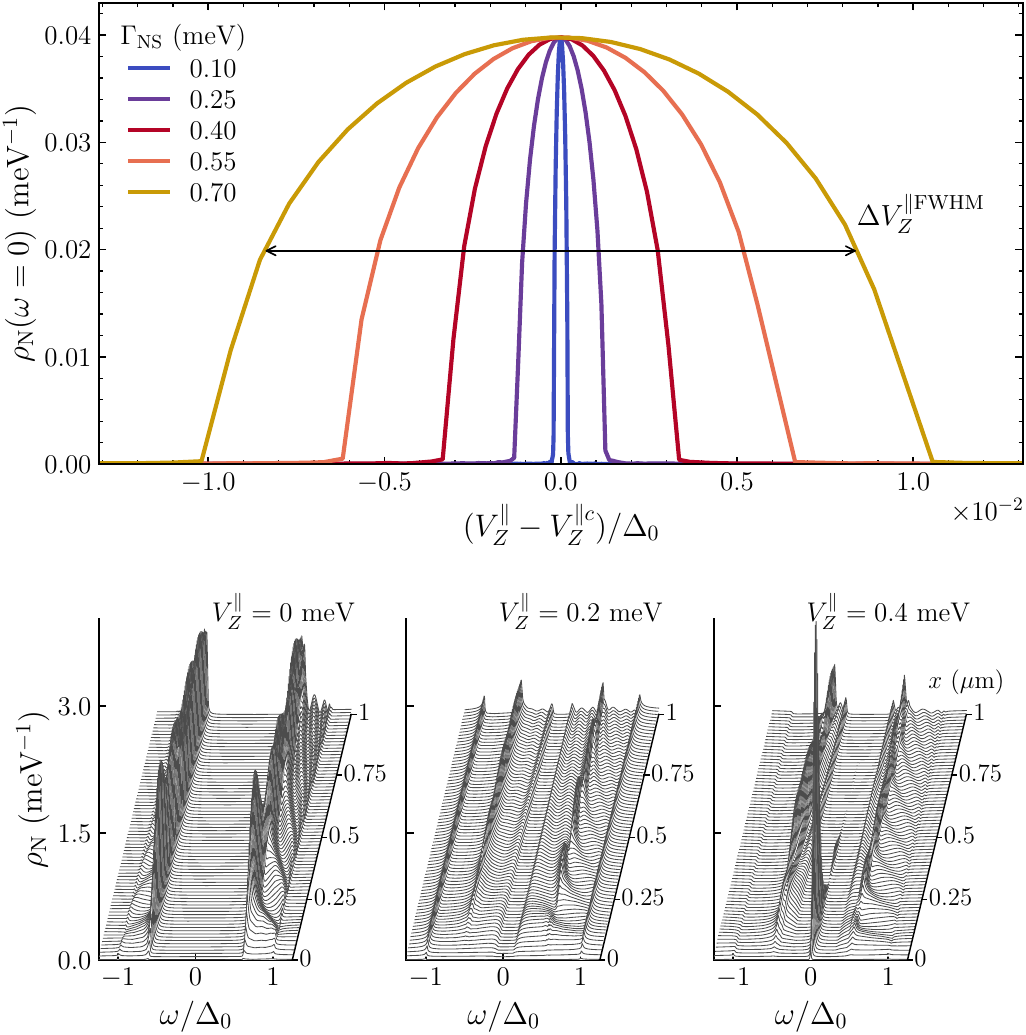}
\caption{Top: Zero-energy density of states at the bulk wire, $\rho_{\rm N}(\omega=0)$, as a function of $(V^{\parallel}_Z - V^{\parallel c}_Z)/\Delta_0 $, with  $V^{\parallel c}_Z$ the critical Zeeman energy where the topological transitions occurs, for several couplings $\Gamma_{\rm NS}$. Notice that the width grows as $\Gamma_{\rm NS}^2$. The lower panels show the LDOS on the wire, $\rho_{\rm N}(x,\omega)$, near the edge of a semi-infinite proximitized wire at $B_\perp=0$, for $V_Z^{\parallel}=0$, $0.2$ (trivial) and $0.4$\,meV (topological) for $\Gamma_{\rm NS}=0.25$\,meV. Each curve corresponds to one site, at a distance $x$ from the edge. In the topological phase, a Majorana bound state appears at $\omega=0$, localized at the edge (its peak is cut). The three panels share the same vertical scale. Parameters in Appendix \ref{appendix:parameters}. }
\label{fig:parallel}
\end{figure}

Next we consider the bulk wire in a field along the wire ($V^{\perp}_Z=q_n=0$). The topology of the gapped phases is determined by the zero-frequency effective Hamiltonian
\begin{equation}
\begin{split}
\label{Heff}
H_{\rm eff}(k) &= -\left[{\cal G}^a(k,0)\right]^{-1}\\
&= {\cal H}(k) + \Sigma^{{\rm diff, N},a}(0)\;,
\end{split}
\end{equation}
through the Pfaffian invariant
\begin{equation}
\begin{split}
(-1)^{\cal Q} = {\rm sgn\,Re}\Big\{&{\rm Pf}\!\left[H_{\rm eff}(0)\sigma_y\tau_y\right]\\
&\times{\rm Pf}\!\left[H_{\rm eff}(\tfrac{\pi}{a})\sigma_y\tau_y\right]\Big\}.
\end{split}
\end{equation}
The phase diagram in the $(\mu,V^{\parallel}_Z)$ plane follows closely the rigid-gap boundary $V^{\parallel}_Z=\sqrt{\mu^2+\Gamma_{\rm NS}^2}$, although with parameters renormalized by the self-energy. Writing the zero-frequency self-energy in the low-energy sector as $\Sigma^{{\rm diff, N},a}(0)\simeq i\Gamma_{qp}-\delta\mu\,\tau_z+\Gamma_p\,\tau_x+\delta V^{\parallel}_Z\,\sigma_x$, with
\begin{equation}
\begin{split}
&\Gamma_p=\tfrac14{\rm Re\,Tr}\big[\tau_x\Sigma\big],\quad \delta\mu=-\tfrac14{\rm Re\,Tr}\big[\tau_z\Sigma\big],\\
&\delta V^{\parallel}_Z=\tfrac14{\rm Re\,Tr}\big[\sigma_x\Sigma\big],\quad \Gamma_{qp}=\tfrac14\big|{\rm Im\,Tr}\,\Sigma\big|,
\end{split}
\end{equation}
the Pfaffians at $k=0$ and $k=\pi/a$ can be evaluated in closed form,
\begin{equation}
\begin{split}
(-1)^{\cal Q}={\rm sgn}\Big\{&\big[\tilde\mu^2+\Gamma_p^2-\tilde V^{\parallel 2}_Z\big]\\
&\times\big[(4t_N-\tilde\mu)^2+\Gamma_p^2-\tilde V^{\parallel 2}_Z\big]\Big\},
\end{split}
\end{equation}
with $\tilde\mu=\mu+\delta\mu$ and $\tilde V^{\parallel}_Z=V^{\parallel}_Z+\delta V^{\parallel}_Z$. The transition therefore occurs at $V^{\parallel c}_Z=\sqrt{\tilde\mu^2+\Gamma_p^2}-\delta V^{\parallel}_Z$: the induced pairing $\Gamma_p$ replaces $\Gamma_{\rm NS}$ (with $\Gamma_p<\Gamma_{\rm NS}$, reflecting the energy dependence of the self-energy), the chemical potential is shifted by the real part of the normal self-energy, and the Zeeman energy is renormalized by the spin-polarized response of the shell. The damping $\Gamma_{qp}$, being proportional to the identity, drops out of the invariant. However, the transition is broadened by inverse proximity (Fig.~\ref{fig:parallel}, top). Near the transition, the zero-energy density of states can be approximated as
\begin{equation}
\begin{split}
\rho_{\rm N}(0)&\simeq \frac{1}{\pi}\!\int\! dk\,\frac{\Gamma_{qp}}{m^2+v^2k^2+\Gamma_{qp}^2}\\
&=\frac{1}{v}\frac{\Gamma_{qp}}{\sqrt{m^2+\Gamma_{qp}^2}}\;,
\end{split}
\end{equation}
where $m=\tilde V^{\parallel}_Z-\sqrt{\tilde\mu^2+\Gamma_p^2}$ is the gap of the low-energy mode at $k=0$ and $v=\alpha_R\Gamma_p/\sqrt{\tilde\mu^2+\Gamma_p^2}$ its velocity (in units of energy$\times$length), obtained by projecting the spin--orbit term onto the two $k=0$ states that cross at the transition. The quasiparticle damping is due to the pair breaking that Zeeman and spin--orbit coupling in the wire induce on the shell through $\Sigma^{{\rm diff,S}}$; to leading order
\begin{equation}
\Gamma_{qp}\simeq \frac{\Gamma_{\rm NS}^2}{8\pi\nu\alpha\Delta}\;,\qquad \Delta V^{\parallel \rm FWHM}_Z\simeq 2\sqrt3\,\Gamma_{qp}\;.
\end{equation}
The broadening is therefore controlled by the ratio $\Gamma_{\rm NS}^2/\nu$ and becomes small for a shell with a large density of states. 
The lower panels in Fig.~\ref{fig:parallel} illustrate the evolution of the wire local density of states $\rho_{\rm N(}x_i,\omega)={\rm Im}{\cal G}^a_{ii}(\omega)/\pi$ on a semi-infinite wire as the magnetic field is increased across the topological transition. It illustrates the well-known fact that a Majorana bound state appears at the wire edge ~\cite{Stanescu2011, Chevallier2013} as well as the presence of a well-defined proximity induced gap. 

\section{Perpendicular field}

In what follows, ``topological'' refers to $B_\parallel=0.92$\,T ($V_Z^{\parallel}=0.4$\,meV, $\mu$ at the band bottom), well inside the topological phase for $\Gamma_{\rm NS}=0.2$\,meV, and ``trivial'' to $B_\parallel=0$, unless stated otherwise.

\label{sec:perp}
\subsection{Loop currents and the phase divider}
\begin{figure}[tbp]
\includegraphics[width=\columnwidth]{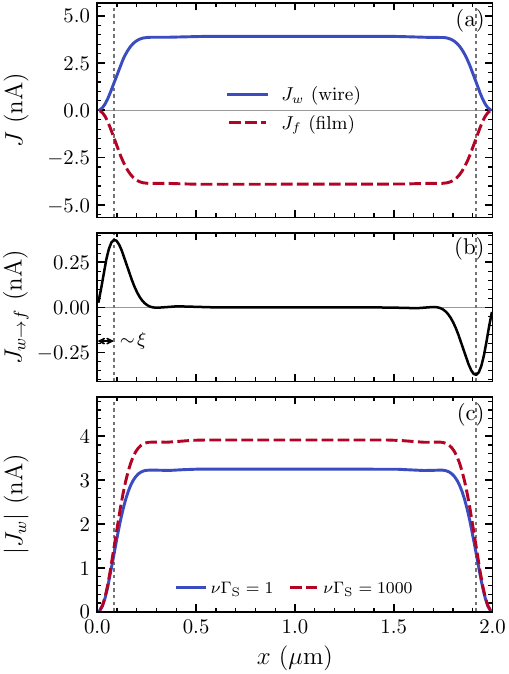}
\caption{Spatial structure of the equilibrium loop current for $B_\perp=0.1$\,T in the trivial regime. (a): wire and shell currents ($\nu\Gamma_S=1000$); they cancel to within 1--2\%. (b): current transferred from wire to shell, concentrated near the ends on a scale set by the coherence length $\xi$. (c): wire current for two shell stiffnesses. $L=2 \mu$m, $N=154$; other parameters in Appendix \ref{appendix:parameters}.} 
\label{fig:loop}
\end{figure}

\begin{figure*}[tp]
\includegraphics[width=0.85\textwidth]{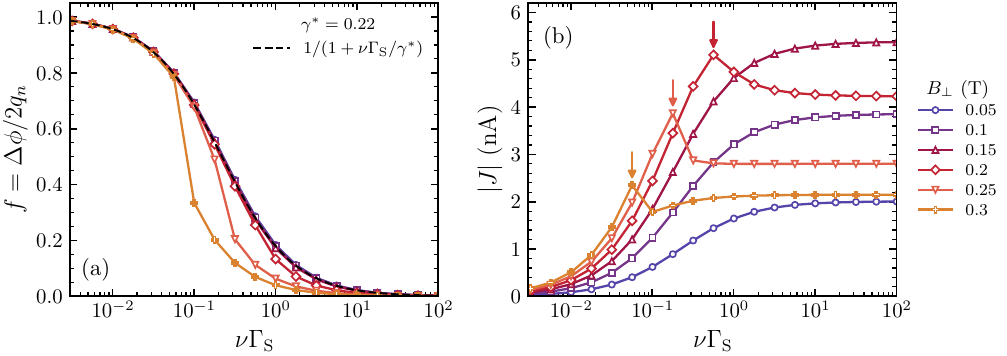}
\caption{Bulk wire in a perpendicular field, trivial regime ($V^{\parallel}_Z=0$), including both the Peierls phase $q_n$ and $V^{\perp}_Z$. (a) fraction of the Peierls phase absorbed by the shell, $f=\Delta\phi/2q_n$, versus the shell stiffness $\nu\Gamma_S$, for $B_\perp = 0.05$--$0.3$\,T; dashed: divider formula (Eq.~(\ref{divider})) with $\gamma^*=0.22$. (b) loop current $|J|$. For $B_\perp \geq 0.2$\,T the current reaches a maximum (arrows): beyond it, for stiffer shells, the gap of the wire closes, $|J|$ drops to a lower plateau, and $f$ departs from the divider formula. Parameters in Appendix \ref{appendix:parameters}.}
\label{fig:divider}
\end{figure*}

A field perpendicular to the wire threads flux between wire and shell. In equilibrium, with no net current through the leads, the current carried by the wire must return through the shell forming a supercurrent loop, as illustrated in Fig.~\ref{fig:loop} for a finite wire of length $L=2\mu{\rm m}$. As can be observed, the loop closes near the ends of the shell, with current transferring from the wire to the film in one end and oppositely in the other on a distance of the order of the coherence length $\xi$. We have further checked that this current distribution is mostly insensitive to the coupling with the external leads $\Gamma_{L,R}$.

The Peierls phase is then shared between wire and shell. If the order parameter winds as $\Delta_j\propto e^{i\phi_j}$, a gauge transformation $\psi_j\to e^{i\phi_j/2}\psi_j$ restores a uniform $\Delta$ and replaces $q_n$ by
\begin{equation}
q_{\rm eff}=q_n-\frac{\Delta\phi}{2}=(1-f)\,q_n\;,\qquad f=\frac{\Delta\phi}{2q_n}\;,
\end{equation}
where $\Delta\phi$ is the phase drop between neighboring nodes. 
A uniform twist therefore preserves (magnetic) translation invariance and all bulk quantities depend on $q_{\rm eff}$ only. Treating wire and shell as two superconductors in parallel with kinetic inductances ${\cal L}_{\rm wire}$ and ${\cal L}_{\rm film} \propto1/(\nu\Gamma_S)$, and imposing $J_w+J_f=0$, yields a kinetic-inductance divider formula for $f$,
\begin{equation}
f=\frac{{\cal L}_{\rm film}}{{\cal L}_{\rm film}+{\cal L}_{\rm wire}}\simeq\frac{1}{1+\nu\Gamma_S/\gamma^*}\;,
\label{divider}
\end{equation}
where $\gamma^*$ is the wire stiffness in units of the shell coupling. Figure~\ref{fig:divider} shows that the numerical results collapse onto Eq.~(\ref{divider}) with $\gamma^*\simeq0.22$, independently of $q_n$, as long as the wire remains gapped. Deviations with respect to Eq.~(\ref{divider}) occur for fields larger than $B_{\perp} \sim 0.16$ T when, depending on its stiffness, the wire becomes gapless.

For a clean Al shell, $\nu\Gamma_S\gg\gamma^*$ and $f\sim10^{-3}$: the shell is rigid and the full orbital phase acts on the wire. Only shells with a stiffness comparable to that of the wire (very thin or strongly disordered films, high-kinetic-inductance materials) absorb a sizable fraction of the phase. The loop current saturates at a few nA for $B_\perp\sim0.1$\,T in the stiff limit and exhibits a non-monotonic behavior as a function of $\nu\Gamma_S$ for larger fields when the wire becomes gapless. The transition to the gapless phase is indicated by the arrows in the right panel of Figure~\ref{fig:divider}.  

\subsection{Doppler shift and anomalous phase}

\begin{figure*}[tp]
\includegraphics[width=0.9\textwidth]{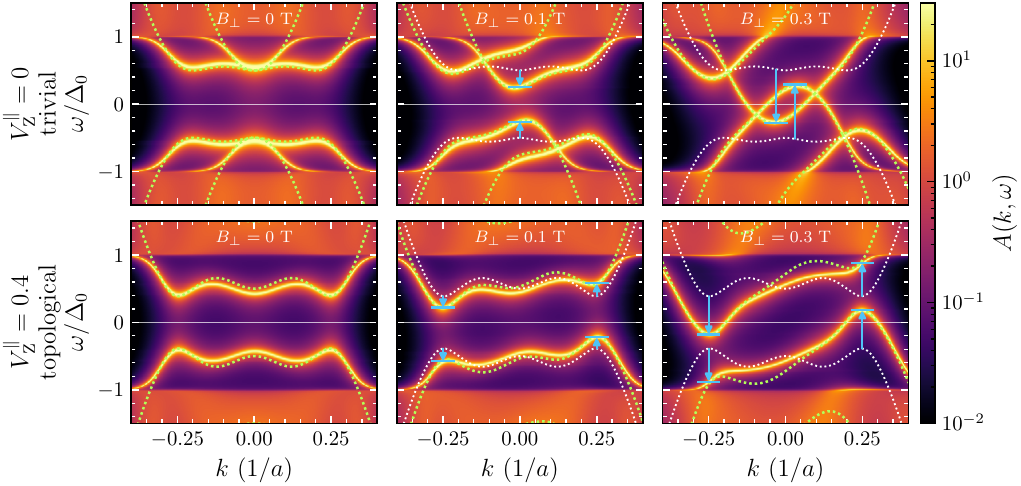}
\caption{Spectral function of the bulk wire versus momentum for $B_\perp=0$, 0.1 and 0.3\,T (left to right), in the trivial regime ($B_\parallel=0$, top) and the topological regime ($B_\parallel=0.92$\,T, $V^{\parallel}_Z=0.4$\,meV, bottom), for a rigid shell ($q_{\rm eff}=q_n$). Yellow dots: analytic Andreev branches, white dots: analytic branches for $B_\perp=0$; arrows: shift of the gap edges with respect to $B_\perp=0$. Parameters in Appendix \ref{appendix:parameters}.}
\label{fig:kspec}
\end{figure*}

The residual phase tilts the quasiparticle spectrum. Pairing in band $b$ couples an electron at $sk_F^b+q_{\rm eff}$ with a hole at $q_{\rm eff}-sk_F^b$ ($s=\pm1$ labels the Fermi points), and the corresponding Andreev branch is shifted by
\begin{equation}
D_{b,s}=\tfrac12\Big[\epsilon_b\big(sk_F^b+q_{\rm eff}\big)-\epsilon_b\big(q_{\rm eff}-sk_F^b\big)\Big],
\end{equation}
with $\epsilon_b(k)=\xi(k)+b\sqrt{V^{\parallel 2}_Z+(2\alpha\sin ka+V^{\perp}_Z)^2}$ the normal-state bands ($b=\pm1$) and $\xi(k)=\epsilon_0-2t_N\cos ka$ the spin-independent dispersion of Eq.~(\ref{Hk}),
which to linear order reads
\begin{equation}
D_{b,s}\simeq s\Big[(1-f)\,\hbar v_bq_n/a+b\,V^{\perp}_Z\sin\theta_b\Big],
\label{doppler}
\end{equation}
where $v_b$ is the Fermi velocity of band $b$ and $\sin\theta_b=2\alpha\sin k_F^ba/\sqrt{V^{\parallel 2}_Z+4\alpha^2\sin^2k_F^ba}$ the spin projection on the spin--orbit axis.
The branch energies follow from $\omega(R+\Gamma)=s_p\Gamma\Delta+D_{b,s}R$, with $R=\sqrt{\Delta^2-\omega^2}$, $\Gamma\equiv\Gamma_{\rm NS}$ and $s_p$ the projection of the pairing onto the branch ($s_p=\sin\theta$ for a helical branch). The gap at a Fermi point closes when $|D|=s_p\Gamma$. This description treats the shell as a rigid bulk BCS superconductor (uniform $|\Delta|$, twist $q_{\rm eff}$, no inverse proximity), but keeps the full energy dependence of the proximity self-energy $\Sigma=\Gamma(-\omega+\Delta\tau_x)/R$, rather than a constant induced gap; the numerical results below include the self-consistent shell Green functions.
Figure~\ref{fig:kspec} compares this analytic description with the full spectral function.

Equation~(\ref{doppler}) contains two contributions. The orbital term changes sign between the Fermi points and is a genuine Doppler tilt in both regimes. The $V^{\perp}_Z$ term behaves differently. For $V^{\parallel}_Z=0$ both helical bands cross the Fermi level and receive opposite tilts, which cancel in the net current and in the transport asymmetry discussed in Sec.~\ref{sec:nonrecip}; $V^{\perp}_Z$ then only acts as a Zeeman splitting that lowers the gap edge. In the topological regime only the lower band remains, and $V^{\perp}_Z\sin\theta$ survives as an anomalous phase $q_0\simeq V^{\perp}_Z\sin\theta/\hbar v_T$, i.e. the wire acquires a finite pair momentum, the bulk counterpart of the anomalous ($\varphi_0$) Josephson effect \cite{Buzdin2008,Szombati2016}. We have verified this directly: with $q_n=0$ and $V^{\perp}_Z\neq0$, a loop current of 2.3\,nA appears in the topological regime ($B_\perp=0.16$\,T), changes sign with $V^{\perp}_Z$, is reduced to 0.5\,nA in a spin-split trivial wire and vanishes exactly for $V^{\parallel}_Z=0$. For our sign convention the anomalous term competes with the orbital one, reducing the loop by about 30\% in the linear regime; for the opposite relative sign, which depends on the device geometry and on the sign of $g$, the two terms add. The divider formula, Eq.~(\ref{divider}), then generalizes to $f\to(1-q_0/q_n)f$ for a soft shell.

\begin{figure*}[t!]
\includegraphics[width=0.9\textwidth]{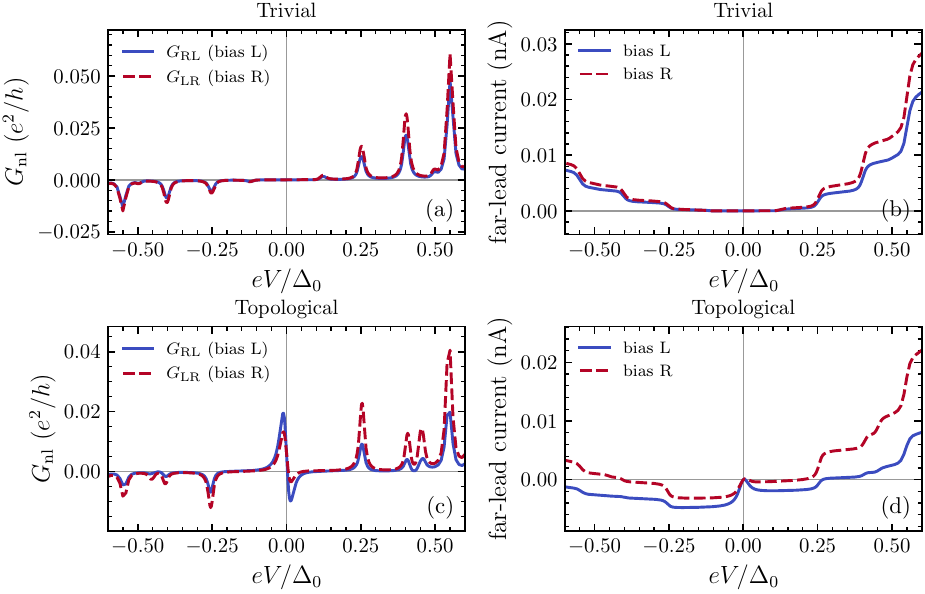}
\caption{Nonlocal conductances $G_{RL}$ (bias on L, measured at R) and $G_{LR}$ (bias on R, measured at L), and the corresponding far-lead currents, for a $1\,\mu$m wire ($N=77$) with the equilibrium order parameter. Top: trivial ($V_Z^{\parallel}=0$), $B_\perp=0.16$\,T, bottom: topological ($B_\parallel=0.92$\,T, $V^{\parallel}_Z=0.4$\,meV), $B_\perp=0.16$\,T. Parameters in Appendix \ref{appendix:parameters}.}
\label{fig:nonrecip}
\end{figure*}

\begin{figure}[h!]
\includegraphics[width=\columnwidth]{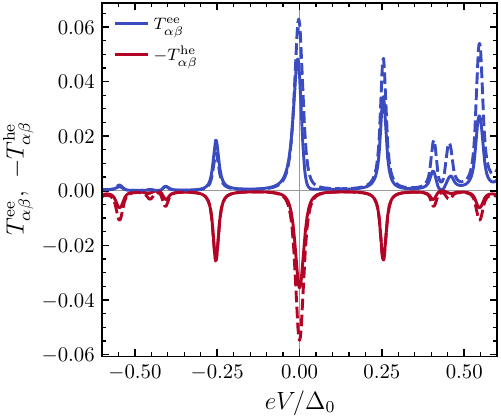}
\caption{Decomposition of the nonlocal conductance into elastic cotunneling (EC, $T^{ee}_{\alpha\beta}$ blue) and crossed Andreev reflection (CAR, $T^{he}_{\alpha\beta}$ red) for the topological phase ($B_\parallel=0.92$\,T, $V^{\parallel}_Z=0.4$\,meV) at $B_\perp=0.16$\,T. Solid: bias applied at the left lead, current measured at the right lead; dashed: bias at the right lead, measured at the left. Parameters in Appendix \ref{appendix:parameters}.}
\label{fig:nonrecip2}
\end{figure}

In the trivial regime the gap closes first at the $k\approx0$ pocket, around $B_\perp\approx0.16$\,T, while in the topological regime the lowered outer pocket controls the gap, which closes at $B_\perp\approx0.19$\,T. In a finite wire the Doppler shift is reduced by mixing of the two pockets at the ends: the lowered edge of the topological wire at 0.16\,T is at $0.06\Delta_0$ in the bulk, $0.12\Delta_0$ for $L=3\,\mu$m and $0.25\Delta_0$ for $L=1\,\mu$m. 

\subsection{Non-reciprocal nonlocal transport}
\label{sec:nonrecip}

A perpendicular field yields also important consequences on the wire transport properties, in particular on its nonlocal conductances $G_{RL}$ and $G_{LR}$. Treating the quasiparticles as non-interacting and keeping the order parameter fixed at its equilibrium value, the zero-temperature nonlocal conductances at bias $V$ follow from the finite wire Green functions between the end sites $1$ and $N$ (scattering approximation) \cite{review}
\begin{equation}
G_{RL}(V)=\frac{dI_R}{dV_L}=\frac{e^2}{h}\Big[T^{ee}_{RL}(eV)-T^{he}_{RL}(eV)\Big],
\label{GRL}
\end{equation}
with
\begin{equation}
\begin{split}
T^{ee}_{RL}(\omega)&=4\Gamma_L\Gamma_R\,{\rm Tr}\big[P_e\,{\cal G}^r_{N1}(\omega)\,P_e\,{\cal G}^a_{1N}(\omega)\big],\\
T^{he}_{RL}(\omega)&=4\Gamma_L\Gamma_R\,{\rm Tr}\big[P_h\,{\cal G}^r_{N1}(\omega)\,P_e\,{\cal G}^a_{1N}(\omega)\big].
\end{split}
\label{TRL}
\end{equation}
$G_{LR}$ follows from Eqs.~(\ref{GRL})--(\ref{TRL}) by exchanging $1\leftrightarrow N$ and $L\leftrightarrow R$. Here the trace runs over spin and Nambu indices, ${\cal G}^r_{ij}=({\cal G}^a_{ji})^\dagger$, and $I_R$ is the current flowing from the wire into lead $R$. $T^{ee}$ describes elastic cotunnelling (EC), an electron injected at one end leaving as an electron at the other, and $T^{he}$ crossed Andreev reflection (CAR), in which it leaves as a hole.

\begin{figure*}[t]
\includegraphics[width=0.75\textwidth]{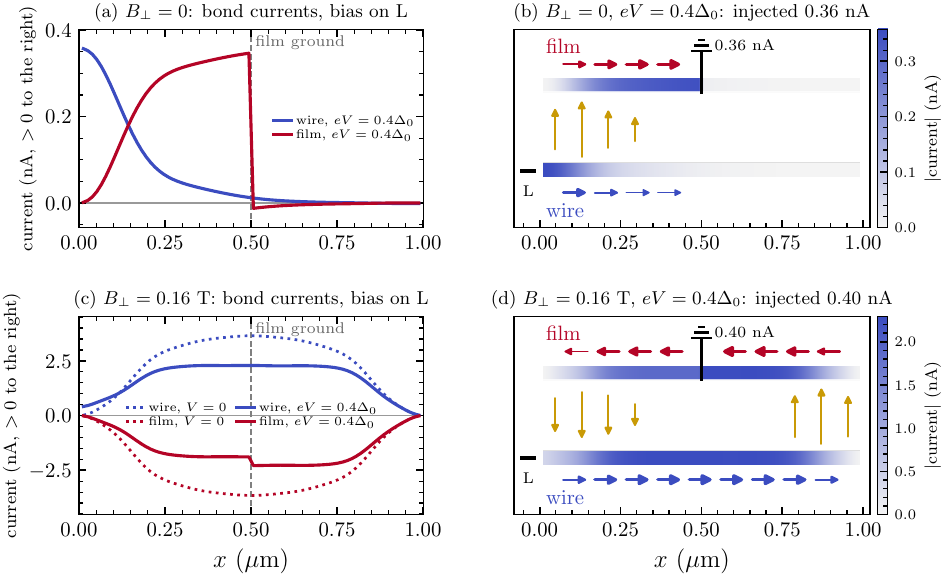}
\caption{(a) and (c): Bond currents in wire and shell for a $1\,\mu$m ($N=77$) wire biased on the left lead ($eV=0.4\Delta_0$), with the right lead grounded and the shell grounded at its centre; full self-consistent Keldysh calculation. Top: $B_\perp=0$; bottom: $B_\perp=0.16$\,T (topological regime), where dotted lines show the $V=0$ loop current. (b) and (d): schematic lane picture, with arrows indicating the wire-to-shell transfer. Parameters in Appendix \ref{appendix:parameters}.}
\label{fig:noneqpaths}
\end{figure*}

By mirror symmetry $G_{RL}(q_{\rm eff})=G_{LR}(-q_{\rm eff})$, so any difference between the two nonlocal conductances is odd in $q_{\rm eff}$ and vanishes for a shell that absorbs the whole phase. The tilt moves the gap edge at one Fermi point down and at the other up by the same amount $\delta$, which follows from the branch equation of the previous subsection with $D=\pm D_{b,s}$; to linear order $\delta\simeq|D_{b,s}|\,R_0/[\Gamma+(\Delta^2-2E_0^2)/R_0]$, with $E_0$ the gap edge at $B_\perp=0$ and $R_0=\sqrt{\Delta^2-E_0^2}$, so that $\delta\simeq|D_{b,s}|$ for $\Gamma\ll\Delta$ and $\delta<|D_{b,s}|$ at stronger coupling. Within the energy window $E_0-\delta<E<E_0+\delta$ opened by the tilt, only the lowered pocket carries quasiparticles; its right movers are hole-like and its left movers electron-like. Within this picture, an electron injected would therefore reach the right lead as a hole, which would require CAR processes, while one injected from the right could reach the left lead as an electron by EC processes. Thus $G_{RL}$ and $G_{LR}$ could differ, even in sign. As illustrated in Fig.~\ref{fig:nonrecip}, although such an extreme situation does not generally occur for finite wires in the range of parameters that we explore, significant non-reciprocity appears in the nonlocal conductance, both in the trivial (panel a) and in the topological regime (panel c). As expected, in this last case the non-reciprocity is more pronounced as the outer band derives from a single helical band in the normal state. 
As shown in panels b and d, non-reciprocal transport is also noticeable in the integrated non-local currents both for positive and negative bias.

Further insight is provided by the decomposition into EC and CAR contributions shown in Fig.~\ref{fig:nonrecip2} for the topological case. As can be observed, the CAR contribution is symmetric in the applied bias, i.e. $T^{he}_{\alpha\beta}(V)=T^{he}_{\alpha\beta}(-V)$, which is a consequence of the symmetric coupling to the leads in our model. Such symmetry is not observed in the EC contribution. For positive bias, $V>0$, most of the non-reciprocity is due to the EC contribution, which is larger than the CAR one both when applied on the left or right lead. In contrast, for negative bias the CAR contribution is dominant and the non-reciprocity is less pronounced.    

We note that for a disordered wire tuned close to the topological transition the nonlocal conductance has been predicted to be odd in bias, $G_{RL}(V)=-G_{RL}(-V)$, to leading order at low bias, when transport is dominated by the critical, charge-neutral Majorana modes \cite{Kurilovich2026}. Our wires are far from this regime, and $G_{RL}(V)$ shows no definite parity at $B_\perp=0$ (not shown); in a perpendicular field, however, the subgap signal is carried by the nearly neutral states of the Doppler-lowered pocket ($k\simeq\pm k_F$), and $G_{RL}(V)$ becomes approximately odd, as can be observed in Fig.~\ref{fig:nonrecip}. 

\subsection{Current distribution out of equilibrium}
\label{sec:noneq}
\begin{figure}[h!]
\includegraphics[width=0.9\columnwidth]{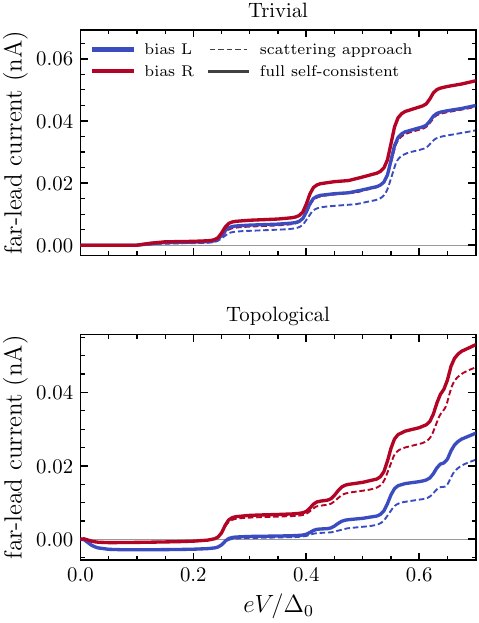}
\caption{Far-lead currents at $B_\perp=0.16$\,T for the trivial and the topological phase: scattering approach with equilibrium order parameter (dashed lines) and full self-consistent Keldysh calculation (full lines) in the trivial (top panel) and topological (lower panel) cases.}
\label{fig:noneqnonlocal}
\end{figure}

We finally apply the full non-equilibrium scheme to a $1\,\mu$m wire biased on one lead, with the other lead grounded and the shell grounded at a point on its center, Eq.~(\ref{eq:ground_k}). Figure~\ref{fig:noneqpaths}a shows that the current injected from the biased lead is transferred from the wire to the shell within $\sim150$--200\,nm of the injecting end, and is then carried by the shell to the ground, as schematized in Fig.~\ref{fig:noneqpaths}b. Only a tiny fraction of the injected current reaches the opposite lead.

In a perpendicular field (Figs.~\ref{fig:noneqpaths}c-d), the injected current coexists with the loop current. When the bias reaches the Doppler-lowered level, the loop current drops: the occupation of the lowered pocket counteracts the equilibrium supercurrent. The path followed by the transport current between the injection region and the ground depends on how the shell is grounded; the transfer region near the injector does not.

Self-consistency is essential for current conservation: with a frozen order parameter the shell keeps its equilibrium return current and conservation is violated by about the whole injected current. 
With the order parameter frozen at its equilibrium value, the Keldysh lead currents agree with the self-consistent ones within 1–3 \%. The scattering approximation, Eqs.~(\ref{GRL}, \ref{TRL}), captures all spectral features but underestimates the far-lead current above the gap edge, because it neglects the non-equilibrium population of the shell, as illustrated in Fig. \ref{fig:noneqnonlocal}. This difference disappears when the shell relaxation $\eta$ is strong.

\section{Non-Hermitian topology}
\label{sec: non-hermitian}

\begin{figure}[h!]
\includegraphics[width=\columnwidth]{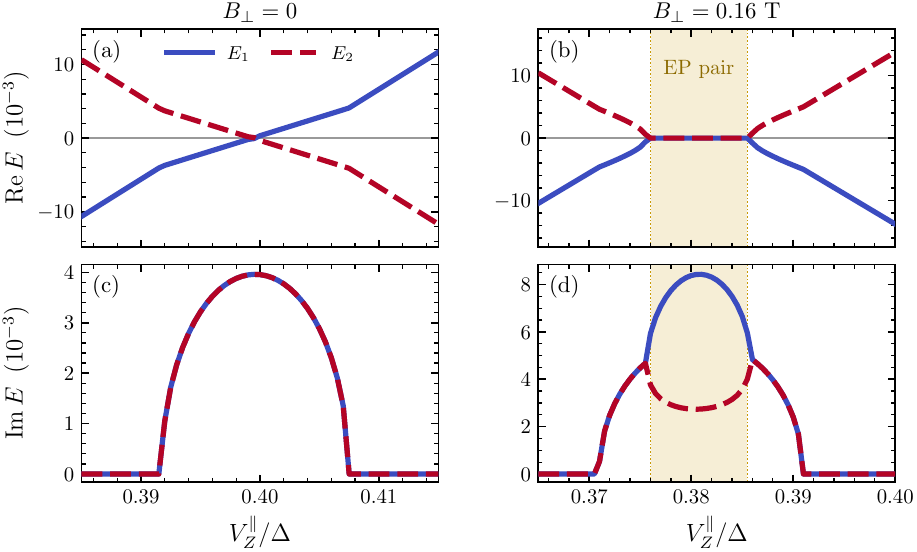}
\caption{Real and imaginary parts of the two $k=0$ levels of $H_{\rm eff}$ closest to zero energy across the topological transition, without (left) and with (right) a perpendicular field, for the bulk toy model ($t_N=5$, $\alpha=0.5$, $\mu=0$, $\nu=10$, $\Gamma_{\rm NS}=0.4$, shell gap $\Delta=1$; with $B_\perp=0.16$,\ T: $q_n=0.05$, $V^{\perp}_Z=0.07$). With $B_\perp$ the crossing splits into a pair of exceptional points bounding a window where ${\rm Re}\,E=0$.}
\label{fig:ep}
\end{figure}

The effective Hamiltonian $H_{\rm eff}$ is non-Hermitian because $\Sigma^{{\rm diff, N},a}(0)$ has an anti-Hermitian part, so that its topology falls within the framework of non-Hermitian band theory \cite{Shen2018,Gong2018,Bergholtz2021}. In contrast to previous studies of hybrid nanowires, where non-Hermiticity arises from the coupling to normal leads \cite{SanJose2016,Avila2019}, here it is a bulk property, originating in the quasiparticle damping induced by the shell.

Without $B_\perp$ this part is proportional to the identity in the low-energy sector: all levels acquire the same damping and the transition is a single crossing broadened by $\Gamma_{qp}$. With $B_\perp$ the anti-Hermitian part acquires a $\sigma_y\tau_y$ component, comparable to the identity part. Particle--hole symmetry pairs the $k=0$ levels as $(E,-E^*)$, which allows only two configurations: $\pm a+ib$ or $ib_1, ib_2$. The transition between them occurs through exceptional points, which here are symmetry protected (codimension one) \cite{Budich2019,KawabataBesshoSato2019}. The single crossing therefore splits into a pair of exceptional points bounding a finite window in which ${\rm Re}\,E=0$ and the line-gap invariant is undefined (Fig.~\ref{fig:ep}), reminiscent of the bulk Fermi arcs of disordered nodal systems \cite{KoziiFu}. In this window the two zero-energy modes have different lifetimes. Notice that the results in Fig.~\ref{fig:ep} correspond to a bulk toy model with a small density of states in the shell. This choice only enlarges the anti-Hermitian part of $\Sigma^{{\rm diff, N},a}(0)$, which scales as $\Gamma_{qp}\propto\Gamma_{\rm NS}^2/\nu$, so that the structure around the transition can be resolved. The structure itself is fixed by particle--hole symmetry and does not depend on the parameters: for realistic shells the same pair of exceptional points appears, but the window between them is of the order of $\Gamma_{qp}$, i.e.\ orders of magnitude narrower than the gap.

In the gapless regime the complex spectrum of $H_{\rm eff}(k)$ encloses area and has a nonzero winding around a point gap, which implies a non-Hermitian skin effect: open-chain eigenstates accumulate at one end \cite{YaoWang2018,Okuma2020}. However, we find that for realistic parameters, the effect is weak. The left/right asymmetry of the damping is only about 10\% of the damping itself, so the skin length exceeds the damping length by an order of magnitude: it is above $100\,\mu$m for Al-like shells and $\sim 6$--$16\,\mu$m for shells with a ten times smaller density of states. The directional attenuation of zero-energy quasiparticles is dominated by the kinematic effect of the tilt, which gives different velocities to right and left movers, and is thus a probe of the Doppler shift rather than of the point-gap topology.

\section{Conclusions}
\label{sec:conclusions}
We have presented a Green-function method that combines a ballistic description of the semiconducting channel with a diffusive description of the superconducting shell. It reduces to the Usadel equations in the appropriate limit and conserves current in equilibrium and out of it. Applied to proximitized nanowires, it shows that inverse proximity broadens the topological transition in a parallel field. In a perpendicular field, supercurrent loops form between wire and shell, with the phase partitioned as predicted by the kinetic-inductance divider formula. A rigid Al shell leaves the full Doppler shift acting on the wire which produces non-reciprocal nonlocal transport in both trivial and topological regimes. It also renders the effective Hamiltonian genuinely non-Hermitian, with a pair of exceptional points at the transition and a weak skin effect. Out of equilibrium, the injected current redistributes between wire and shell while the nonlocal signals remain essentially unchanged. 

We expect that some of these predictions could be tested experimentally in either partial-shell semiconductor nanowire devices or 1D wires defined on proximitized 2DEGs. In partial-shell nanowires covering two or three facets, a perpendicular field would have a component normal to some of the facets. There, it also suppresses superconductivity in the film itself, through orbital depairing and eventually vortex entry, so that the induced gap should close at lower fields and depend on the field orientation relative to the facets. Since the shell nodes reduce to the Usadel description, this effect can be included in the present scheme through a depairing term in
the node self-energies with the local field component normal to each facet.

A natural extension is to two-dimensional hybrid devices, where the present theory can be directly applied to analyze the microwave electrodynamics of these systems as probed by kinetic-inductance measurements in \cite{Phan2022, Feyrer2026}.
It could likewise be applied to analyze superconducting diode effects in Majorana nanowires \cite{Santra2026}. We also foresee application of the present formalism to analyze the interplay of thermal and charge transport in this kind of devices.

\begin{acknowledgments}
We acknowledge funding from the Spanish MCIN/AEI through Grants No.~PID2023-150224NB-I00 and the ``Mar\'{\i}a de Maeztu'' Program for Units of Excellence in R\&D (CEX2023-001316-M). The authors used Claude Opus 5.5 (Anthropic) to assist in writing and debugging the Python code for the numerical simulations and the plotting scripts. The authors designed the model and the numerical methods, and verified the code against analytical limits and internal consistency checks.
\end{acknowledgments}

\appendix
\section{Analytical integrations}
\label{appendix:analytical}
Linearizing the node dispersion, the $k$ sum in Eq.~(\ref{advanced-coupled}) is done exactly,
\begin{equation}
G^a_i = \nu\!\int\! d\xi\,\left(M_i-\xi\right)^{-1}\tau_z = -\pi\nu\, M_i\left(-M_i^2\right)^{-1/2}\tau_z \;,
\label{node}
\end{equation}
with $M_i=\tau_z[(\omega-i\eta)-H_i-\Sigma^{{\rm diff,S},a}_i]$, i.e.\ the node function is a matrix sign function, $G^a_i=-i\pi\nu\, S_i\tau_z$ with $S_i={\rm sign}(Y_i)$ and $Y_i=-i\tau_z[(\omega-i\eta)-H_i-\Sigma^{{\rm diff,S},a}_i]$. 

For a translationally invariant wire the local Green function follows from the poles of ${\cal A}(k,\omega)=\omega-{\cal H}(k)-\Sigma^{{\rm diff,N},a}(\omega)$ in the complex $k$ plane \cite{Alvarado2020},
\begin{equation}
\begin{split}
{\cal G}^a_{\rm loc}(\omega) &= \frac{a}{2\pi}\int_{-\pi/a}^{\pi/a}\! dk\,{\cal A}^{-1}(k,\omega)\\
&= -i a\!\!\sum_{{\rm Im}\,k_j>0}\frac{u_j w_j^\dagger}{w_j^\dagger\,\partial_k{\cal H}(k_j)\,u_j}\;,
\end{split}
\label{poles}
\end{equation}
with $\det{\cal A}(k_j,\omega)=0$ and $u_j$, $w_j$ the right and left null vectors. For finite chains we use recursive Green functions; all integrations over $\omega$ in equilibrium are performed on contours away from the real axis.

The same linearization allows the $\xi$ integration of the Keldysh component, Eq.~(\ref{gpm-coupled}), to be carried out analytically. Writing $(\omega\mp i\eta)-\xi\tau_z-H_i-\Sigma^{{\rm diff,S},r/a}_i=\tau_z\left(M^{r/a}_i-\xi\right)$, with $M^r_i=\tau_z\,(M^a_i)^\dagger\,\tau_z$, and diagonalizing $M^a_i=V_i\Lambda_iV_i^{-1}$, $\Lambda_i={\rm diag}(\lambda_1,\dots,\lambda_4)$, the integrand becomes a product of scalar resolvents in the eigenbasis,
\begin{equation}
G^{+-}_i=\nu\,\tau_z V_i^{-\dagger}\left[\int\! d\xi\,\frac{\big(V_i^\dagger\,\Sigma^{{\rm diff,S},+-}_i V_i\big)_{mn}}{(\lambda_m^*-\xi)(\lambda_n-\xi)}\right]V_i^{-1}\tau_z \;.
\end{equation}
The integral vanishes unless the two poles lie on opposite sides of the real axis, which, since $\lambda_m^*$ and $\lambda_n$ are involved, requires ${\rm sign}\,{\rm Im}\,\lambda_m={\rm sign}\,{\rm Im}\,\lambda_n\equiv s$. Closing the contour then gives
\begin{eqnarray}
G^{+-}_i&=&i\pi\nu\,\tau_z V_i^{-\dagger}\left[D_i\circ\big(V_i^\dagger\,\Sigma^{{\rm diff,S},+-}_i V_i\big)\right]V_i^{-1}\tau_z \;,\nonumber\\
\left(D_i\right)_{mn}&=&\frac{s_m+s_n}{\lambda_n-\lambda_m^*}\;,
\label{node-keldysh}
\end{eqnarray}
where $\circ$ denotes the element-wise product and $s_n={\rm sign}\,{\rm Im}\,\lambda_n$. Equation~(\ref{node-keldysh}) is a linear map, $G^{+-}_i={\cal K}_i\big[\Sigma^{{\rm diff,S},+-}_i\big]$, fixed once the advanced problem is converged. In equilibrium, $\Sigma^{+-}=n_F(\omega)(\Sigma^a-\Sigma^r)$, and it reduces to $G^{+-}_i=n_F(\omega)(G^a_i-G^r_i)$ with $G^a_i$ given by Eq.~(\ref{node}). Since $\Sigma^{{\rm diff,S},+-}_i$ couples neighbouring nodes and the wire, the Keldysh problem at each energy is a sparse linear system for the $4\times4$ blocks $G^{+-}_i$ along the shell, coupled to the wire through ${\cal G}^{+-}$. We solve it by an $LU$ factorization of the shell chain, iterated with the wire recursion until convergence.

\section{Frequency integration of the currents}
\label{appendix:contour}
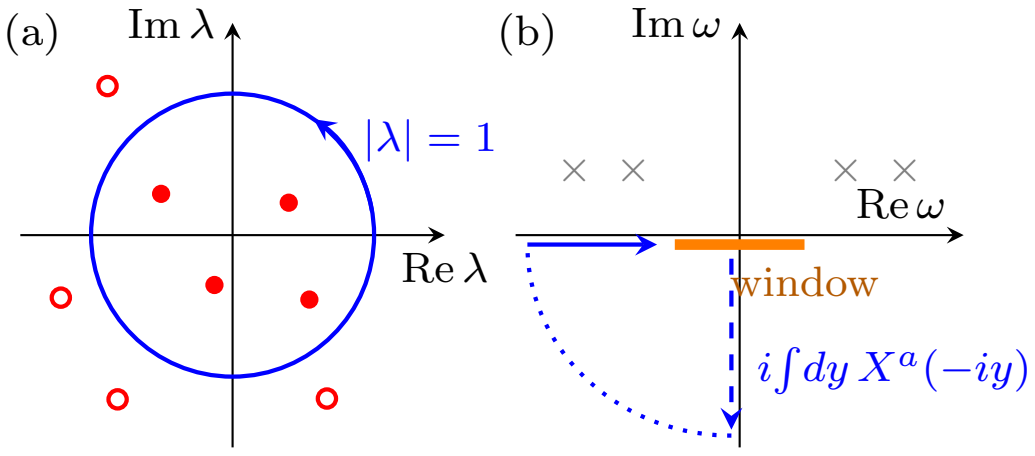
\begin{figure}[tbp]
\centering
\begin{tikzpicture}[>=stealth,scale=0.78,every node/.style={font=\footnotesize}]
\begin{scope}
\draw[->] (-1.8,0) -- (1.8,0) node[below] {${\rm Re}\,\lambda$};
\draw[->] (0,-1.8) -- (0,1.8) node[left] {${\rm Im}\,\lambda$};
\draw[thick,blue] (0,0) circle (1.2);
\draw[thick,blue,->] (10:1.2) arc (10:55:1.2);
\node[blue,right] at (40:1.25) {$|\lambda|=1$};
\foreach \a/\r in {30/0.55,150/0.7,250/0.45,320/0.85} \fill[red] (\a:\r) circle (2.2pt);
\foreach \a/\r in {130/1.65,200/1.55,235/1.7,300/1.6} \draw[red,thick] (\a:\r) circle (2.2pt);
\node at (-1.7,1.7) {(a)};
\end{scope}
\begin{scope}[xshift=4.3cm]
\draw[->] (-1.9,0) -- (1.9,0) node[above left] {${\rm Re}\,\omega$};
\draw[->] (0,-1.8) -- (0,1.8) node[left] {${\rm Im}\,\omega$};
\draw[line width=2pt,orange] (-0.55,-0.08) -- (0.55,-0.08);
\node[orange!70!black,below] at (0.55,-0.12) {window};
\draw[thick,blue,->] (-1.8,-0.08) -- (-0.7,-0.08);
\draw[thick,blue,dashed,->] (-0.07,-0.2) -- (-0.07,-1.65);
\draw[thick,blue,dotted] (-0.07,-1.7) arc (270:180:1.73 and 1.62);
\foreach \x in {-1.4,-0.9,0.9,1.4} \node[gray] at (\x,0.55) {$\times$};
\node[blue,right] at (0.0,-1.15) {$i\!\int\!dy\,X^a(-iy)$};
\node at (-1.8,1.7) {(b)};
\end{scope}
\end{tikzpicture}
\caption{(a) Poles of the wire Green function in the complex $\lambda=e^{ika}$ plane: those inside the unit circle (full dots, modes decaying to the right) contribute to Eq.~(\ref{poles}), those outside (open dots) do not. (b) Frequency integration of the currents: the contribution of occupied states, involving only advanced functions $X^a$ (singularities, $\times$, in the upper half-plane), is rotated from the negative real axis onto the negative imaginary axis; only the bias window around $\omega=0$ is integrated on the real axis.}
\label{fig:contour}
\end{figure}

The currents, Eq.~(\ref{currents}), involve integrals of ${\cal G}^{+-}$ over all occupied energies. We write $G^{+-}=\theta(-\omega)(G^a-G^r)+\delta G^{+-}$, where $\delta G^{+-}$ is nonzero only in a window $|\omega|\lesssim e|V|+12k_BT$ around the Fermi level, where $T$ is the temperature, which we assume to be zero in all the presented calculations. The first term involves only advanced (retarded) functions, analytic in the lower (upper) half-plane, so that the integral over $\omega<0$ can be rotated onto the imaginary axis,
\begin{equation}
\int_{-\infty}^{0}\!d\omega\,X^a(\omega)=i\int_{0^+}^{\infty}\!dy\,X^a(-iy)\;,
\end{equation}
where the integrand is smooth and decays rapidly; we evaluate it with a Gauss--Legendre rule on a logarithmic grid in $y$ (Fig.~\ref{fig:contour}b). Only the window term requires the full Keldysh solution on the real axis, on a grid fine enough to resolve the subgap resonances.

In the shell nodes the small phenomenological broadening $\eta$, of Dynes type, mimics inelastic relaxation in the film. We take $\eta=5\times10^{-3}\Delta$, equal to the step of the energy grid. It sets the residual subgap density of states of the shell, but it does not affect the gap edges or the induced gap, which we
checked by halving $\eta$. In the wire a much smaller broadening is added, corresponding to the limit of no relaxation. Out of equilibrium, $\eta$ together with the coupling to ground controls how fast the quasiparticles injected into the shell relax. It therefore controls the difference between the full Keldysh result and the scattering approximation discussed in Sec.~\ref{sec:noneq}, a
difference that vanishes for strong relaxation.

\section{Parameters}
\label{appendix:parameters}
Table~\ref{tab:params} summarizes the parameters used in most calculations (aimed to represent realistic InAs/Al wires) except in Fig. \ref{fig:zerofield}(a, b) which corresponds to an unrealistically small $\nu$, and Fig. \ref{fig:ep} where we use a toy model to illustrate the effect. The parameters are chosen as follows: We discretize the wire with
$a=13$\,nm. The hopping $t_N=\hbar^2/(2m^*a^2)\simeq10$\,meV corresponds to the InAs effective mass
$m^*\simeq0.023\,m_e$~\cite{Levinshtein2007}, and $\epsilon_0=2t_N-\mu=20$\,meV places the chemical
potential at the bottom of the band, $\mu=0$. The Rashba coupling $\alpha=1$\,meV corresponds to
$\alpha_R=2\alpha a\simeq26$\,meV\,nm and to a spin-orbit length $l_{\rm so}=\hbar^2/(m^*\alpha_R)
=a\,t_N/\alpha\simeq130$\,nm, within the range extracted from weak antilocalization in InAs
nanowires, $l_{\rm so}\simeq50$--$200$\,nm~\cite{Shabani2016, Hansen2005,Dhara2009,Roulleau2010,EstevezHernandez2010}.
The Zeeman energies $V_Z^{\parallel,\perp}=\tfrac12 g\mu_B B_{\parallel,\perp}$ use the bulk InAs value
$|g|=15$ ~\cite{Konopka1967, Pidgeon1967}, so that $\tfrac12 g\mu_B=0.434$\,meV/T.  
The field $B_\perp$ also enters through the Peierls phase per bond, $q_n=eB_\perp y_{\rm eff}a/\hbar$,
where $y_{\rm eff}=15$\,nm is the effective distance between the shell and the wire states ~\cite{Antipov2018,Mikkelsen2018, Haxell2023}; this gives $q_n=0.296\,B_\perp$.

\begin{table}[h]
\caption{Parameters of the realistic InAs/Al half-shell wire ($a=13$\,nm), Energies in meV with magnetic fields in T.}
\label{tab:params}
\centering
\begin{tabular}{lc}
\hline\hline
Parameter & Value \\
\hline
$t_N$             & 10\,meV \\
$\epsilon_0$      & 20\,meV \\
$\alpha$          & 1\,meV \\
$V_Z^{\parallel}$ & $0.434\,B_\parallel$\,meV \\
$V_Z^{\perp}$     & $0.434\,B_\perp$\,meV \\
$q_n$             & $0.296\,B_\perp$ \\
$\Delta_0$        & 0.2\,meV \\
$\Gamma_S$        & 10\,meV \\
$\nu$             & 100\,meV$^{-1}$ \\
\hline\hline
\end{tabular}
\end{table}

For the shell we take $\Delta_0=0.2$\,meV, as measured in thin epitaxial Al
shells~\cite{Court2008}.
The coupling between film nodes is fixed by the
diffusion constant, $\Gamma_S \sim \hbar D/a^2$.
We estimate $D\simeq 25$--$30$\,cm$^2$/s from normal-state resistivity of thin epitaxial Al shells \cite{Vaitiekenas2020PRB,Ibabe2023}, using Einstein's relation ~\cite{Akkermans2007}, which suggests $\Gamma_S=10$\,meV. Notice, however, that since $\nu\Gamma_S \gg \gamma^*$, the shell is rigid and the results are insensitive to the precise value of $\Gamma_S$
(as shown in Fig.~\ref{fig:divider}). 

The density of states per spin
of a film node is $\nu=g(\varepsilon_F)\,n_{\rm at}V_{\rm node}/2$, with
$g(\varepsilon_F) \simeq 0.57$\,states/(eV\,atom) \cite{AshcroftMermin}, $n_{\rm at}=60.2$\,nm$^{-3}$ and
a node volume of $13\times100\times5$\,nm$^3$ covering two facets, which gives $\nu\simeq110$\,meV$^{-1}$ (we take $\nu=100$\,meV$^{-1}$). 

Finally, the wire--shell coupling $\Gamma_{\rm NS}$ can vary greatly from device to device. We explore its effect in Figs.~\ref{fig:zerofield} and ~\ref{fig:parallel}, and set it to $ 0.2$\,meV in the rest, corresponding to an intermediate coupling regime in which the induced gap in the InAs is of the order of the Al gap, as observed in epitaxial InAs/Al nanowires~\cite{Chang2015,Krogstrup2015}.

\bibliography{paperbib}

\end{document}